%% file: COLI_template.tex
\documentclass[final]{clv2025}
\usepackage{lineno}
\usepackage{amsmath}
\usepackage{booktabs}
\usepackage{tikz}
\usepackage{tabularx}
\usepackage{array}
\usepackage{rotating}

\usepackage{todonotes}

\jvol{vv}
\jnum{nn}
\jyear{2025}

\dochead{Position Paper}

\runningtitle{An Ethical Standard for AI-led Interviews}
\runningauthor{Vitsakis, Carlsen, Frederiksen, Gårdhus, Rogers}

\begin{document}

\title{An Ethical Standard for AI-led Interviews}

\author{Nikolas Vitsakis\thanks{Equal contribution}\textsuperscript{,}\setcounter{footnote}{2}\thanks{Corresponding authors}$^{,1}$, Hjalmar Bang Carlsen$^{*,\dagger,2}$, Fie Lejre Frederiksen$^{*,2}$, Tobias Priesholm Gårdhus$^{*,2}$, Anna Rogers$^{1}$}

\affilblock{
    \affil{IT University of Copenhagen\\\quad \email{nvit@itu.dk}}
    \affil{University of Copenhagen\\\quad \email{hc@sodas.ku.dk}}
}

\maketitle

\begin{abstract}
Using large language models (LLMs) to conduct qualitative interviews has the potential to revolutionise the field of qualitative research.  %
While there is a growing literature on the data quality of AI-led interviews, little work has addressed the ethical consequences of replacing human interviewers with AI systems. Our work addresses that gap from the perspective of ethical guidelines for qualitative interviewing in social sciences. We identify the ethical practices underpinning conventional human-led qualitative interviewing, examine the tensions that arise when replacing the human interviewer with an AI system, and propose a set of provisional ethical standards for studies employing AI-led interviews. Our approach is based on prioritizing the principles of truthfulness, restraint, control, respondents being understood, and confidentiality.

\end{abstract}

\section{Introduction} \label{sec:Introduction}

The use of Large Language Models (LLMs) to conduct qualitative interviews has the potential to revolutionise the field of qualitative research. Human-led interviews set the gold standard for how participants make sense of their lived experiences, but gathering those insights takes a lot of time, coordination and skilled labour \citep{pitts2022benefits, baker2012many}, which has limited the sample sizes. AI-led interviews address these limitations by replacing the human interviewer with LLMs, allowing for such data to be collected at scale \citep{gaardhus2026ainterviewer, chopra2023conducting, wuttke-etal-2025-ai}. %

The existing literature has sought to operationalise qualitative standards of data quality into metrics for evaluating AI-led interviews. The specificity, relevance, and depth of responses elicited in AI-led interviews have been compared with those of responses collected through open-ended surveys \citep{geiecke2024conversations} and human-led interviews \citep{wuttke-etal-2025-ai}. While a growing body of literature examines the consequences of replacing human interviewers with AI systems for data quality, to our knowledge, no corresponding effort has been made to understand the ethical consequences of this substitution.

In this position paper we argue that replacing human with AI-interviews fundamentally reshapes the ethical relationship between the parties involved in an interview, and the nature of the interview encounter itself. The resulting issues go beyond the problems mentioned in the current literature, such as privacy and informed consent \citep{panfilova2026ai, wuttke-etal-2025-ai, handa2025interviewer, li2026agentic}. According to the best practices in qualitative interviewing in social sciences, summarized in \autoref{sec:qualitative_interviews}, the human interviewer is a morally accountable and empathically capable individual. They are responsible for appropriately framing the encounter before the interview, listening empathically during it, and treating the resulting data appropriately afterwards. 

We argue that replacing human interviewers with AI systems creates a set of ethical tensions, arising from AI systems’ lack of moral accountability and empathy. Specifically, we discuss the tensions with truthfulness vs empathy (\ref{sec:empathy}), depth vs restraint (\ref{sec:inexhaustability}), responsiveness vs control (\ref{sec:accountability}), being counted vs being understood (\ref{sec:interpretative-debt}), and model performance vs confidentiality (\ref{sec:confidentiality}). In \autoref{sec:standard} we further propose five principles for a new ethical standard to guide and assess the design of studies based on AI-led interviewing. Our proposed standard prioritises the principles of \textit{truthfulness, restraint, control, being understood, and confidentiality}, and it offers practical guidance for navigating the trade-offs in specific studies.

\section{Background: AI-led interviews} \label{sec:background}

\subsection{What are AI-led interviews?}

\textit{AI-led interviews} \cite{geiecke2024conversations} are an umbrella term for qualitative interviews piloted by NLP systems. Examples include AI-powered chatbots for conversational surveys \citep{xiao2020tell}, interview chatbots \citep{xiao2020if}, and AI conversational interviewing \citep{wuttke-etal-2025-ai}, among others. They all refer to the same type of interaction: a one-on-one, long-form conversation structured to resemble human-led qualitative interviews. Interviewers formulate main and follow-up questions based on an interview guide structured around their research goals, while the interviewee provides answers. The interface may be voice-based \citep[e.g.,][]{wuttke-etal-2025-ai, pang2025humanlike} or text-based \citep[e.g.,][]{chopra2023conducting}. The system may be embodied or non-embodied. The embodiment could take digital forms, such as virtual avatars \citep[e.g.,][]{krajcovic2026talking}, or physical forms, such as humanoid robots \citep[e.g.,][]{pang2025humanlike}. This work focuses on the interview component, irrespective of embodiment or modality.

\subsection{The promise of AI-led interviews}
\label{sec:promise}

The clearest strength of AI-led interviews compared with human-led interviews is the sharp reduction in the labour costs, traditionally associated with coordinating and conducting responsive, open-ended interviews \citep{chopra2023conducting, wuttke-etal-2025-ai, panfilova2026ai}. The scale of the data collection process allows for a bottom-up representation of the experiences of \textit{distinct groups}, drawing on interviewees’ own words. This contrasts with how standardised surveys represent populations through a predefined universe of responses specified by the researcher. One of the main goals of AI-led interviews is thus to bridge the divide between surveys and qualitative interviews, by offering both the depth needed to understand what people mean, and the breadth needed to support generalisation beyond the specific sample \citep{chopra2023conducting, wuttke-etal-2025-ai}.

This promise is typically framed as one of \textit{replacing the human interviewer by AI}. For example,  \citet{wuttke-etal-2025-ai} to explore ``the potential of replacing human interviewers with large language models'' (p.~179), arguing that ``by eliminating the costly need for human interviewers, LLMs could enable scalable in-depth conversations'' (p.~180). Evaluations follow the same logic, benchmarking AI interviewers against human interviewers \citep{wuttke-etal-2025-ai} or ``human experts'' \citep{geiecke2024conversations}. As \citet[p.~157]{jack2026automating} observe of these and similar, most treat AI-led interviews as innovations ``to be benchmarked on response quality, engagement, guideline adherence, or user satisfaction'', rather than ``as socially situated encounters''.

Yet if AI systems are to replace the human interviewers, they must take over not only the interviewer's tasks but also the ethical obligations that come with the role (\autoref{sec:qualitative_interviews}), and benchmarks of data quality cannot tell us whether it does so.

\subsection{Ethical considerations of AI-led interviewing in current work}

Existing ethical considerations surrounding AI-led interviews have primarily focused on informed consent, privacy, and interviewee satisfaction. They address important questions concerning the disclosure of the model and provider used to conduct AI-led interviews, the risk of re-identification when interview data are shared, and implementation-related safeguards \cite{chopra2023conducting,wuttke-etal-2025-ai,10.1145/3706598.3713120,gaardhus2026ainterviewer}. Furthermore, several studies measure interviewee satisfaction as a means of assessing the consequences of AI-led interviewing for interviewees \citep{xiao2020tell, chopra2023conducting, wuttke-etal-2025-ai, geiecke2024conversations, jacobsen2025chatbots}. 

Yet, the ethical obligations associated with open-ended interviewing extend beyond informed consent, privacy, and interviewee satisfaction. The open-ended and unpredictable nature of qualitative interviewing requires, as we argue in the following section, additional ethical considerations. To the best of our knowledge, the only current works devoted fully to ethics-related issues are \citet{li2026agentic}, who focus on deanonymisation, and \citet{zhang2026ethics}, who study AI-generated follow-up questions offered to human interviewers. Neither proposes an overall ethical framework for AI-led interviews.

\section{Ethical obligations of qualitative interviewing} \label{sec:qualitative_interviews}

This section presents our summary of the ethical guidelines that are part of normal human-led qualitative interviews, divided into principles that apply before (\autoref{sec:before}), during (\autoref{sec:interactional_requirements}) and after (\autoref{sec:after}) the interview. This is not intended or claimed to be a comprehensive summary of all relevant social science practices. What we present is our selection of aspects most relevant to AI-led interviewing, based on the authors' own practice as qualitative interviewers and social scientists. This is an interdisciplinary work, which we hope would facilitate further engagement between NLP and social sciences.

Some of the presented aspects are \textit{procedural}, settled in advance through ethics review and consent. Others are \textit{ethics in practice}, judgements made as unforeseen `ethically important moments' arise \citep{guillemin2004ethics}. Both presuppose a human interviewer.

\subsection{\textbf{Before the interview: ethical preparation and framing requirements}
}\label{sec:before}
\begin{quote}
    \textit{\textbf{Core principle:} before the interview, the interviewer must frame the encounter -- what kind of relationship this is, on what terms, and what will happen to what is said.}    
\end{quote}

Preparation for most qualitative interviews involves two kinds of work. One is getting to know the topic and the field, which later allows the interviewer to judge which questions are appropriate and what their consequences might be. The other is framing: how the researcher presents themself, the project and the interview, and thus what kind of relationship is established, on what terms, and with what consequences. 

\citet{martin2017thinking} offers a test of adequate framing: if participants would feel betrayed on reading the findings, the fault lies not in what was written, but in a relationship that was not what they believed it to be. The researcher should be able to tell participants, face to face, what they intend to write. This test becomes pressing when the interviewer performs empathy it does not have (to be discussed further in \autoref{sec:empathy}). 
Adequate framing does not make the interview symmetrical (see \autoref{sec:asymmetric_relationship}), but it makes its premises transparent: participants know what kind of relationship they are entering. Informed consent and confidentiality are the established means of securing this transparency \citep{israel2006research}.

We discuss four aspects of this preparation: the consequences of participation, the researcher's own role, informed consent, and confidentiality and anonymity.

\paragraph{Consequences of participation} Researchers must weigh the possible \textit{consequences} of participation in advance: the risk of harm should be as small as possible, and outweighed by the benefits to participants and the value of the knowledge gained \citep{israel2006research}. These consequences extend beyond the individual participants to the wider group they represent \citep{thagaard2004systematik}. Interviews can benefit participants, for instance as an occasion for reflection \citep{wolgemuth2015participants}, but the openness and intimacy of the interview (see \autoref{sec:interactional_requirements}) can also lead them to disclose more than they intended, and would later regret \citep{kvale2009interviews}. Because sensitive topics can surface unexpectedly \citep{dempsey2016sensitive}, weighing these consequences requires the researcher to know the field well, and to be skilled enough to act on that knowledge as the interview unfolds \citep{kvale2009interviews}.

\paragraph{Researcher's own role} Researchers must also reflect in advance on their own \textit{role}. Morally responsible research depends not so much on abstract ethical knowledge, but on the researcher's moral integrity: their sensitivity to moral questions and their commitment to act on them \citep{brinkmann2007good}. This integrity makes the interviewer answerable for what they ask and how they respond; in this sense, the human interviewer is \textit{morally accountable} (see \autoref{sec:accountability}). The role also involves a tension between professional distance and personal friendship. The closeness of the interview can lead researchers to identify so strongly with participants that they lose professional distance \citep{kvale2009interviews}, while rapport can also be cultivated instrumentally to elicit disclosure, which \citet{duncombe2002doing} call `faking friendship'.

\paragraph{Informed consent} Before the interview can begin, participants should give \textit{informed consent}. Depending on the institution and the applicable regulation on human subject research, they may even be legally obligated to do so. Typically, the participants should be told about the overall purpose and procedures of the study, the main features of its design, and the potential risks and benefits of taking part in the research project \citep{kvale2009interviews, thagaard2004systematik, alver1997forskningsetikk}. Participation should be voluntary, and participants should be informed of how, and to what extent, they can withdraw \citep{giehl2025being, robinson2023probing}. Researchers should strike a balance: too much detail can overwhelm or bias participants, while too little can leave out aspects of the design that matter to them \citep{kvale2009interviews}. Since in open-ended interviews neither party knows in advance what will be discussed, consent is better understood as an ongoing process, renegotiated as the interview moves into new territory \citep{miller2012consenting}.

\paragraph{Confidentiality \& Anonymity} Informed consent also covers \textit{confidentiality}: participants should be told who will have access to the interview material, what the researcher may publish and whether they can see the transcript and the report.

Confidentiality is distinct from \textit{anonymity}, and one is possible without the other \citep{martin2017thinking}. Anonymity is about preventing participants from being individually recognisable, while confidentiality is about not disclosing what they said. Since complete anonymity is almost impossible to ensure for qualitative material \citep{kvale2009interviews}, the usual promise is that of confidentiality. Keeping this promise depends on the researchers' control of the raw material, from which they can omit or alter identifying details before anything is disseminated \citep{wiles2008management, kaiser2009protecting}. Confidentiality also has limits: if a participant reveals a risk of harm to themselves or others, the researcher is ethically obliged to act \citep{thagaard2004systematik, weiss1995learning}.

\subsection{\textbf{During the interview: interactional requirements}
}
\label{sec:interactional_requirements}

\begin{quote}
    \textit{\textbf{Core principle:} during the interview, the interviewer must show interest and a willingness to learn, while protecting the participant’s freedom to decide what and how much to disclose, within a relationship between two human beings that is unequal and open-ended.}
\end{quote}

Guidelines and protocols can prepare the researcher, but they cannot settle what to do in the moment; this is the domain of ethics in practice \citep{guillemin2004ethics}. Drawing on \citet{dreyfus1990morality}, \citet{kvale2009interviews} argue that the highest form of ethical conduct is not based on rule-following but on skilled, experience-based judgement, in which the researcher reflects on their intuitive reactions in situations of doubt. We discuss the three aspects of this judgement: acknowledging the asymmetry of the interview roles, empathetic listening, and seeing the interview as a relationship between two humans.

\paragraph{An asymmetric relationship}
\label{sec:asymmetric_relationship}

Even when the researcher has made the framing clear, and mutual understanding of the interview situation is taken into account, a research interview is not an open and free dialogue between equal partners \citep{kvale2009interviews, weiss1995learning, briggs2003interviewing}. It is still a specific professional conversation with a clearly \textit{asymmetrical relationship}: the interviewer initiates and defines the situation, determines and frames the topic, asks the questions, decides which answers to follow up on, and formally decides when to end the conversation \citep{briggs2003interviewing, kvale2009interviews, brinkmann2007good}. \citet{kvale2009interviews} describe the interview as a one-way dialogue, in which one party asks and the other answers; an instrumental dialogue, serving the researcher's interests rather than being an end in itself. This one-way dialog can in some cases be manipulative dialogue with a more or less hidden agenda. The transparency sought through framing and consent (\autoref{sec:before}) can limit but not remove such an agenda, since disclosing every aim in such cases could bias the answers. They further point out that the interviewer holds a monopoly on interpreting what the interviewee ``really meant'', both during and after the interview (see \autoref{sec:after}).

These asymmetries cannot simply be removed, since they are a part of what makes the research interview a productive professional endeavour, rather than an everyday conversation. What matters is how the interviewer handles them \citep{kvale2009interviews, brinkmann2007good}. In practice, this means using their control over topics, follow-ups and endings with restraint: following the participant's pace, accepting evasions and refusals, and not pressing on matters the participant signals they do not want to pursue \citep{corbin2003unstructured}. Deciding when to probe and when to hold back is therefore an ethical as well as a methodological judgement \citep{robinson2023probing}.

\paragraph{Empathetic listening}

The qualitative interview invites participants to reveal their inner world, their experiences, interpretations and emotions, and sometimes intimate matters they would not otherwise share or even think about. Such sensitive disclosures are often central to the value of the method, and they require a kind of closeness between the interviewer and interviewee. 

The interviewer must exercise what \citet{small2022qualitative} call cognitive empathy: understanding how participants view the world and themselves from their own perspective. Cognitive empathy concerns understanding rather than feeling. It is not the same as sympathy, and the aim is to understand, not to comfort \citep{small2022qualitative} (a distinction we return to in \autoref{sec:solving_empathy}). Yet the attentive listening it requires can blur this line. Participants may value receiving more or less uninterrupted attention from someone who listens closely \citep{weiss1995learning}, but this can also make the interview feel therapeutic and lead them to disclose things they later regret saying \citep{kvale2009interviews, weiss1995learning}.

If the conversation turns to painful topics, the interviewer faces a dilemma: engaging too closely may overstep the participant's boundaries, while keeping too much distance may appear cold \citep{kvale2009interviews, brinkmann2007good}. Because the interview seeks what the researcher does not yet know, the dilemma cannot be settled in advance \citep[p.~146]{martin2017thinking}. It is a judgement made in the moment, with a particular person \citep{kvale2009interviews}. A common way through is active listening, which makes minimal claims about the interviewer's own state. Interviewers suppress many of the cues through which people normally react to what they hear. They offer brief affirmative sounds as a consistent habit, rather than only when they like an answer \citep{martin2017thinking}. They also use neutral probes that invite the participant to say more \citep{weiss1995learning, robinson2023probing}. Rapport and empathy, on this view, are accomplished in the talk itself \citep{prior2018accomplishing}.

\paragraph{A relationship between two humans}

The qualitative interview is not only a method, but also a relationship between two human beings. Interviewing is often described as a craft rather than a rule-governed procedure \citep{kvale2009interviews}, and much of the craft draws on ordinary conversational competence, which interviewers rely on, often without acknowledging it, to interpret answers as the conversation unfolds \citep{smith2016method}. Interpretation thus begins in the interview itself: the participant is heard, and understood, as they speak.
Interviewers also co-produce the accounts they later analyse. Who they are (from their gender and class background to vocabulary and beliefs) shapes what the participants say in front of them, and how they interpret what they hear \citep{small2022qualitative}. Researchers are therefore expected to be self-aware of their own impact on the data \citep{small2022qualitative, weiss1995learning}.

Because the interviewer is present as a person, their moral accountability (\autoref{sec:before}) also operates within the interview itself: they can be questioned, can apologise for and repair a misstep, and can be held responsible for it afterwards. Human interviewers may misinterpret, overstep and fail. Accountability does not prevent this, but it ensures that each failure is attributable to someone who can answer for it. The same presence also has a cost: interpersonal obligation can make it hard to refuse another person's request \citep{flynn2008need}, so the presence that enables trust can also create pressure to disclose or comfort.

The relationship is also embodied. In face-to-face interviews, participants' words come with voice, facial expression and body language, which convey meaning beyond what is said. Perceiving and responding to these cues is central to judging when to probe further and when to hold back \citep{kvale2009interviews}. Such judgements rely on the interviewer's everyday, common-sense knowledge \citep{smith2016method}, anchored in their \textit{lifeworld}.\footnote{In phenomenology, the \textit{lifeworld} is the taken-for-granted world of everyday experience and common-sense knowledge that people live in and rarely question \citep{husserl1970crisis, schutz1973structures}.} Interviewer and interviewee need not share the same lifeworld, but they nevertheless share an embodied existence, and may have had comparable experiences through which they can relate to each other \citep{merleauponty2012phenomenology, zahavi2014self}. The interviewee may therefore also read the interviewer's expressions of understanding or concern against their own experience.

\subsection{\textbf{After the interview: interpretive requirements}}
\label{sec:after}
\begin{quote}
\textit{\textbf{Core principle:} the researcher performing the analysis of the interview data must make a serious effort to understand the participant’s account, and give it the weight it legitimately deserves in the analysis.}
\end{quote}
The ethical challenges of qualitative research become particularly visible when results are presented, because what is presented is never simply the interview data, but the researcher's interpretation of it \citep{thagaard2004systematik}. Analysis and writing follow data collection, but cannot be separated from it \citep{weiss1995learning,thagaard2004systematik}, since interpretation already begins in the interview (\autoref{sec:interactional_requirements}). 

After the interview, the interpretive monopoly described in \autoref{sec:asymmetric_relationship} becomes especially consequential: the participant has no say over what is made of their words, and may not recognise their own account in the researcher's interpretation \citep{borland1991that}. This monopoly carries the responsibility stated in the core principle above. The analytical work also includes the choice of which interviews and passages to use, and how to condense and present them to the reader \citep{ thagaard2004systematik}. Approaches to analysing qualitative material differ widely \citep{jarvinen2020qualitative}, but they share a common norm of \textit{proportionality}:  every interview is read and revisited, and every participant's account has the opportunity to shape the findings \citep{braun2006using}.

Proportionality also means seeking out accounts that contradict the emerging interpretation, rather than setting them aside \citep{lincoln1985naturalistic}. Just like before and during the interview, the researcher remains accountable: they must be able to account for how, and why, a given account has shaped the findings \citep{nowell2017thematic, eldh2020quotations}.

\section{The ethical transformation of the interview: tensions and cost}
\label{sec:ethical_transformation}

As discussed in \autoref{sec:background}, the current work in the area of AI-led interview systems typically focuses on how well such systems fulfil the role of the qualitative interviewer, via analysing the transcripts of the collected interviews \citep[e.g.][]{chopra2023conducting, wuttke-etal-2025-ai, geiecke2024conversations}. Although this might be a good indicator of whether systems produce data of sufficient quality, it does not address whether these systems \textit{should} continue to be conceptualised, designed and implemented as substitutes for human interviewers (see \autoref{sec:promise} for examples). This section is divided into five subsections, each discussing a point of tension between the systems used to conduct AI-led interviews and the ethical cost interviewees might face when participating.

\subsection{Truthfulness vs empathy: mimicking empathy to satisfy interactional norms} 
\label{sec:empathy}
\begin{quote}
    \textit{\textbf{Core tension}: acknowledgement of emotional disclosures in AI-led interviews may help to create a pleasant conversational experience, but this comes at the cost of misrepresenting the nature of the encounter.}
\end{quote}
The wish to comply with the traditional expectation of the interviewer being engaging and empathetic \citep{englander2025interpersonal, prior2018accomplishing} has led designers of AI-led interviews to prompt models to exhibit linguistic markers associated with empathy during text generation. The current systems are seemingly able to mimic empathy through generated outputs with at least some amount of success \citep{panfilova2026ai, jack2026automating}.
 
Yet when we replace a human interviewer with an AI system, we do not simply substitute one speech-producing entity with another. We change the interviewer's capacity to perceive, share, and respond to emotion, which we will refer to as the interviewer's \textit{emotional capacities}. While AI systems may be prompted to 'perform' empathy, they cannot truly empathise with the interviewee \citep{perry2023ai}. Expressions of empathy carry what speech-act theory calls \textit{sincerity conditions}: an expressive speech act is sincere only if the speaker actually is in the psychological state it expresses \citep{searle1969speech, searle1979expression}. If the respondent hears from the AI system ``I'm so sorry you went through that'' -- the system performs the expected acknowledgement, but it cannot meet the act's sincerity condition, because it lacks the capacity to share the emotional state of the interviewee. %
As \citet{perry2023ai} states, ``AI can learn to say the right words---but knowing that AI generated them demolishes any potential for sensing that one’s pain or joy is genuinely being shared''. 

One might object that human interviewers also do not always feel what their expressions imply, and that they, too, sometimes perform empathy they do not genuinely experience. Yet there is a fundamental difference between a human interviewer who may sometimes fail to feel empathy, and a system that is a priori incapable of empathy. Moreover, when such expressions are designed to increase disclosure and deepen respondents' answers, empathy becomes what \citet{habermas1984theory} calls latently strategic action: utterances that present themselves as genuinely emotional empathy but are actually oriented toward eliciting data.

However, a complete lack of empathic language might also fail to meet the interviewee's expectations for acknowledgement. To counteract this, it is common for qualitative interviewers to practise active listening through acknowledgements, while making minimal claims about their own inner state. Probes like ``Can you say more?'' give the interviewee minimal feedback and the opportunity to finish their account, without claiming too much about the interviewer's emotional or interpretative capacity. Assessments of the situation (e.g. ``That sounds like a hard time'') might acknowledge the interviewee by performing empathy, but they also imply that the AI system has the capacity for emotional judgement, and thus conflict with the requirement of truthfulness. 

This is even more the case with affective expressions such as ``I'm sorry to hear that'' or empathic ones like ``I know how you feel''. The latter would rarely be acceptable even in human-to-human interviews, since it claims equivalent epistemic access to the interviewee's experience \citep{heritage2011territories} and thereby infringes on their entitlement to that experience \citep{sacks1984doing}: a claim that is typically both inaccurate and disrespectful.

In sum, the tension lies between the interactional expectations, the absence of real empathy in a natural language system, and the consequences of mimicry. By responding in a manner typically seen as appropriate --- even often expected --- in human-to-human interactions, AI interview systems would be disingenuous toward the interviewee by implying the presence of an ethical counterpart. This is a difficult balancing act between not deceiving the interviewees about the nature of the AI interview systems, and not sacrificing too much of the rapport-building process, which could negatively impact the resulting interview data \citep{prior2018accomplishing, garbarski2016interviewing}.

\subsection{Depth vs restraint: the cost asymmetry between the inexhaustible interviewer and the finite interviewee} 
\label{sec:inexhaustability}

\begin{quote}
    \textit{\textbf{Core tension:} AI intensifies the longstanding tension between eliciting elaborated accounts, and respecting what and how much the respondent is willing to disclose. }
\end{quote}
The automated nature of AI interview systems means they do not bear the same labour costs as human interviewers for coordinating and conducting interviews. This is in fact their primary value proposition. The resulting reduction in cost is what has enabled firms such as Anthropic to conduct 490,074 automated interviews \citep{anthropic2026yourthoughtsonai}. Yet the costs are reduced for the interviewer, not the interviewee. This changed dynamic creates an asymmetry between the inexhaustible AI interview system, and the finite human interviewee. This asymmetry, we argue, alters an ethical feature of the interview situation, previously characterised by roughly comparable mutual costs in time and effort.

For example, probing questions usually help create certainty and deepen respondents' accounts. But each probe also depletes the respondent's finite time, attention, and cognitive and emotional energy \citep{bradburn1978respondent, robinson2023probing}. A human interviewer makes a comparable sacrifice of time and effort in trying to understand the interviewee and formulate questions. This sacrifice also signals the interviewer's sincere interest in the interviewee's account, and the significance of the questions being asked \citep[cf.][]{perry2023ai}. Without a comparable investment of time and effort on the part of the interviewer, the interviewee loses an important signal that the research is worth their time and effort. This also makes it more difficult to justify the costs imposed on the interviewee. Yet forgoing follow-up questions altogether would leave open-ended accounts shallow, undermine the depth of the collected data and, with it, the rationale of doing AI-led interviews. %

The costs of this asymmetry are not confined to the individual interviews. Across a population, AI interviewing also risks contributing to survey fatigue by placing too great a burden on the participants as a whole \citep{leeper2019have}. Survey response rates have fallen dramatically over recent decades \citep{luiten2020survey, leeper2019have}. The causes are several, but one plausible contributor is the sheer number of survey requests people receive \citep{leeper2019have}, suggesting that treating respondents as a common-pool resource is prone to overextraction by researchers who each act independently to maximise their own response rates. 

The costs that AI-led interviews impose must therefore be weighed not only for the individual interviewee, but for the population of interviewees. Many qualitative studies report reaching saturation, the point beyond which additional interviews yield little new material of consequence for understanding the phenomenon, after relatively few interviews. A systematic review of empirical tests places this between 9 and 17 interviews \citep{hennink2022sample}. One may question the exact numbers, but this literature forces researchers to confront a question of proportionality: how many interviews do we actually need? The answer depends on the research question and design. Experimental or comparative studies, which cheap AI-led interviews make newly feasible, may legitimately require far larger samples to support statistical inference, but that need should be argued for, rather than assumed.

\subsection{Responsiveness vs. control: displaced accountability and the open-ended interview} 
\label{sec:accountability}
\begin{quote}
    \textit{\textbf{Core tension:} removing the human interviewer increases the need to anticipate and control ethical conduct, while the open-ended nature of interviews makes complete anticipation and control impossible.}
\end{quote}
Human interviewers can also be understood as research \textit{instruments} \citep{peredaryenko2013calibrating, brown2006interviewer}, bearing moral responsibility for how they conduct and guide interviews. They are present when a participant says something that calls for a departure from the interview guide. They can be held responsible for what they choose to do next. Thus, the human interviewer performs a vital accountability function in open-ended interviews.

Because qualitative interviews are open-ended, questions are typically derived from the interview guide, although each is further tailored to the interviewee's unfolding account. As mentioned earlier, this requires formulating questions in situ, and being accountable for these questions. Hence, when removing humans, we also remove an ethically accountable person from the interview situation. In AI-led interviews, the system determines the flow and boundaries of the interview, and formulates the next question. However, an AI system cannot be held morally accountable for its actions; the researchers remain accountable for their decision to use it and for how they oversee its use \citep{vallor2024gap,unesco2021ethics}. %
We use the term `displaced accountability' to refer to AI-led interviews situations in which the morally accountable entity is absent.

As with any qualitative interview, AI-driven interviews may touch on topics and situations their designers could not have foreseen. What changes is who must respond to such occurrences. In human interviews, such ethically important moments are met through the interviewer's judgment in the moment \citep{guillemin2004ethics}. In AI-led interviews, this judgment must instead be built in beforehand by the system designers who, by the nature of the method, cannot know in advance what situations will arise. 

This is a potentially critical vulnerability of AI-led interviews. For example, current implementations of AI-led interviews suggest ending conversations that veer into sensitive disclosure to avoid ethical violations \citep{geiecke2024conversations}. However, ending a conversation when the participant is openly willing to disclose sensitive information, potentially through great cognitive and emotional effort, can also be problematic and even harmful to them \citep{clay2025danger, pascoe2022afterlife}. On the other hand, probing for further information in cases where a participant is not openly willing to share information can also be harmful \citep{panfilova2026ai}. The ambition to do large-scale qualitative research also further compounds these issues of moral accountability, as it is impossible for researchers to fully oversee the interviews and intervene when necessary.

This implies that, under displaced accountability, it is in the interest of those who administer the interview to keep the interviewing system under their control as much as possible, to minimise the risk of being held accountable for anything that may go wrong. A computer-administered survey asks precisely the questions it is programmed to ask and does not diverge from the interview guide. The human researchers pre-define all questions and actions, and accountability clearly remains with them. Yet this type of control would also undermine the value proposition of AI-led interviewing, namely its capacity to tailor questions to the interviewee's answers.

\subsection{Being counted vs being understood: the interpretative debt in open-ended interviews} 
\label{sec:interpretative-debt}

\begin{quote}
    \textit{\textbf{Core tension:} scaling qualitative interviewing increases the number of people whose accounts can be included, while making it harder to ensure that consequential accounts appropriately influence the researcher's interpretation.}
\end{quote}

The potential benefits of scalability can also become a detriment of this methodology in the data analysis and interpretation stages. Scaling up qualitative interviewing increases the number of people whose accounts can be included, but it also makes it harder to ensure that consequential accounts are appropriately accounted for. When we ask open-ended questions, we ask interviewees to recall particular events and find the words to describe how they experienced and understood them \citep{meitinger2024visual,neuert2023open}. This takes cognitive effort and, when the topic is sensitive, revisiting how they felt at the time can also be emotionally demanding \citep{crowther2012researching}. This sharply contrasts with closed-ended survey items, where respondents are simply asked to choose from a predetermined set of answers. 

This difference has implications for the analysis: the open-ended answer needs to be \textit{understood} appropriately, while the survey response only needs to be \textit{counted} appropriately. If interviewees spend emotional and cognitive energy providing open-ended responses in research, researchers owe them interpretative effort to ensure their account receives the appropriate consequence in the analysis. Failure to do so could be conceptualised as \textit{interpretative debt}.\footnote{We propose the term `interpretative debt' in AI-led interviews, analogously to the existing notions of `technical debt' in AI code \cite{LiuWidyasariEtAl_2026_Debt_Behind_AI_Boom_Large-Scale_Empirical_Study_of_AI-Generated_Code_in_Wild} and `cognitive debt' accruing to users of AI assistants more generally \cite{KosmynaHauptmannEtAl_2025_Your_Brain_on_ChatGPT_Accumulation_of_Cognitive_Debt_when_Using_AI_Assistant_for_Essay_Writing_Task}.}

In a human-led interview, asking and interpretation come together, as interpretation begins during the conversation itself \citep{weiss1995learning, small2022qualitative}. The mere presence of a human interviewer, who actively listens to the interviewee, provides a minimum guarantee of being heard. While not every interviewee or quotation receives equal attention in the final report, the human researcher remains accountable for how the material is interpreted and used, and must be able to account for how any given excerpt has shaped the analysis (\autoref{sec:after}). With AI-led interviews, thousands of participants may describe their experiences in detail, without a researcher hearing any of those accounts as they unfold. Hence the minimum guarantee for being understood is gone, because the empathic listener is gone. The place of interpretation and understanding in AI-interviews solely exists in the phase of analysis after the interview; hence, it is here that the interpretative debt can be paid (at least theoretically). 

The traditional approach to analysing the qualitative material relies on manually reading and interpreting the interviews one-by-one and across interviewees \citep{kvale2009interviews, braun2006using}. In this approach, the interpretative debt is paid because a human researcher pays attention to and interprets the entire corpus and can be held accountable for the use of the material in the final analysis. Yet this necessarily limits the scale of the data collected, and therefore undermines the main rationale for using AI-led interviews in the first place (to scale up the qualitative data collection). 

At the other extreme are automated approaches, in which LLMs (or other automated methods) are used to summarise, code and classify accounts according to emerging themes \citep{chopra2023conducting, geiecke2024conversations, yu2025modular}. In these cases, the human researchers have outsourced the most vital part of the analytical work --- namely reading and understanding the nuances and contexts that shape the results, both within and across individuals. The interviewees' responses have been processed, but not by researchers who can be held accountable for the role a given response has played in the analysis.  %
The interpretative debt has therefore not been paid.

Between these positions lie mixed-methods approaches, which use computational methods to sample texts from diverse areas of the corpus for in-depth reading, on the assumption that this enables researchers to read intensively a selection of documents representing diverse pools of responses. This approach however assumes that we can pay the interpretive debt, by trusting that the computational methods can select representative documents \citep{nelson2020computational}. 
This assumption has, however, been criticised for placing unwarranted trust in the abilities of these methods \citep{carlsen2022computational}. There is little evidence that the current methods do identify the documents that best represent the entire text corpus, so that the entire corpus could be understood via interpretation of those documents, without engaging in extensive and intensive reading across the corpus.

Hence, there remains a fundamental tension in the ambition to both collect large-scale open-ended qualitative interview data, and analyse it at a depth it requires. The scale increases our ability to collect accounts from large and diverse parts of the population -- yet it also undermines our ability to pay the necessary interpretative debt due to the disproportionate increase in the cost during the analytical phase.

\subsection{Model performance vs confidentiality: outsourcing the processing of intimate accounts}
\label{sec:confidentiality}

\begin{quote}
    \textit{\textbf{Core tension:} the language models best equipped for sensitive responsive interviews may require data-processing arrangements, which reduce the researchers' direct control over the intimate accounts from their respondents.}
\end{quote}

Finally, there is an underlying tension between the choice of models that perform the best to satisfy the interactional requirements of the interviews, and the researcher's ability to control the data. AI-led interview studies have predominantly leaned towards using large, closed-source models, due to their ease of configuration and deployment, as well as better generation as compared to smaller open-source or open-weight models \citep{chopra2023conducting, geiecke2024conversations, jack2026automating, dam2026ai}. But when these models are accessed through a commercial API, the participants’ words are transmitted to a third party outside the research team, before researchers have an opportunity to remove identifying details \citep{openai2026yourdata, anthropic2026retention, ollion2024dangers, davison2024ethics}. They also have no real control of what happens to the data afterwards.

These distinctions matter, because confidentiality is part of what researchers owe someone who has entrusted them with a personal account. Even where processing complies with the GDPR, and participants have given informed consent, neither party can fully anticipate what will be said in an open-ended interview. Even the use of distinctive words and phrases can be used to identify a participant \citep{saunders2015anonymising}. %
Improper handling of such data can have serious consequences, such as participants being identifiable following the release of the interview corpus \citep{li2026agentic}. Indeed, after Anthropic released a corpus of 1,250 AI-led interviews, off-the-shelf LLMs with web search re-identified several of the interviewed scientists by cross-referencing details from their interviews with their published work, even though participants could reasonably have believed the release was anonymised \citep{li2026agentic}.

\section{A new ethical standard for AI-led interviews}
\label{sec:standard}

In the previous section, we point to different ethical points of tension that arise when replacing the human interviewer with an LLM counterpart. We now propose a set of ethical standards to address these tensions. Our approach is summarized in \autoref{tab:tensions_standards}. 

Our proposal is inspired by pragmatism, in the sense that these standards are meant to guide action on a case-by-case basis, but are also conceived as provisional, and can be overturned in the face of accumulating evidence \citep{dewey1988human}. We take a weak precautionary position: one that seeks to be cautious in implementing new research technologies, while still allowing for innovation. \citet{kaivanto2026precautionary} describes this approach as combining a weak precautionary principle with a weak innovation principle. Our standards side with protecting the interviewee for three reasons: the method is new and its consequences are uncertain, the costs of error fall primarily on respondents, and the harms in question are often irreversible.

\input{figures/tensions_and_standards_table}

\subsection{AI interview systems should be truthful}
\label{sec:solving_empathy}
 
As discussed in \autoref{sec:empathy}, since LLMs cannot feel empathy, they cannot meet the sincerity condition of empathic expressions, and generating such expressions is therefore deceptive. Our default position is that the AI system should not communicate \textit{emotional} empathy, because \textit{truthfulness} should be prioritised over the conversational norms.

\citet{perry2023ai} distinguishes cognitive empathy (recognising and understanding others' emotional states) from emotional empathy (sharing those emotions) and motivational empathy (concern for the other's well-being and willingness to act on it), and suggests that only the first is within AI's reach. Since cognitive empathy concerns understanding rather than feeling (\autoref{sec:interactional_requirements}), expressing it makes no claim to a shared emotional state, and so need not violate the sincerity condition. However, many in the NLP community would object to applying even the term `cognitive empathy' to LLMs. However, many in the NLP community would also object to the use of the term `cognitive empathy' with respect to LLMs. There is an ongoing debate on whether LLMs could be said to understand natural language the way humans do \cite{BenderKoller_2020_Climbing_towards_NLU_On_Meaning_Form_and_Understanding_in_Age_of_Data,MitchellKrakauer_2023_debate_over_understanding_in_AIs_large_language_models}. 

Our position is that it is not necessary for the AI interviewer systems to commit to the claim that human-like understanding of speech does happen. It is possible to simply stick with the framing of AI-led interviewing as a natural language processing system. The model processes its input and produces some output. That output could then be truthfully presented back to the interviewee as evidence of whether the model managed to process the input correctly or not. Sentences like ``You described [this stressful situation], can you say more about it?'' or ``You mentioned that you felt [unfairly treated]. Is that an accurate summary?'' therefore fall within the proposed standard. Such summaries are also what experienced interview practitioners ask of AI interview systems: they reject formulaic affirmations (``That's interesting!'') as hollow, but want evidence that what they said has been understood \citep{dam2026ai}. Some practitioners may consider it appropriate in their context to explicitly characterize the system as `understanding' the respondents, but it is a choice that should be made explicit, rather than assumed.

As for motivational empathy and emotional empathy, their mimicry by AI interviewer systems is clearly problematic. The researchers should explicitly justify their decision to have AI interviewer systems performing empathy, because this is deception, and, where its purpose is to elicit more disclosure, latently strategic (\autoref{sec:empathy}). Better data alone is therefore not a sufficient justification. There can be cases where some deception of participants can be justified \citep{christensen1988deception, seeman1969deception}, e.g., if the data is so important for both the interviewees and society as a whole that it justifies forms of deception that will not harm participants both in the short and the long term. 

Beyond empathy-related dimensions, we strongly advocate that researchers consider the necessity of any other anthropomorphism-related aspects of their system, such as using names, human(-like) avatars, or describing actions it can or cannot perform (e.g., taking notes). 
Such elements could reinforce the well-documented tendency to anthropomorphise LLM-based systems \cite{abercrombie2023mirages}, which could increase expectations of empathy.

\subsection{AI-interview studies should respect and reciprocate interviewee effort}
\label{sec:balancing_inexhaustability}

As discussed in \autoref{sec:inexhaustability}, the inexhaustibility of AI removes the mutual sacrifice of time and effort that exists in human-led interviews. Both time and effort serve as limits for what the researcher can ask of the interviewee. At the same time, these costs also signal that the questions and probes are important and worth asking. Our default position is therefore that every demand placed on interviewees, within and across interviews, must be justified by the research question. Just because an AI system can always ask another question, or conduct another interview, is never in itself a reason to do so. Since the interviewer's effort can no longer signal the value of the interviewee's contribution, the study design and research process has to carry that weight instead. Researchers should \textit{respect} interviewees' effort by keeping it bounded, and \textit{reciprocate} it by committing to make use of what they receive.

Within a single interview, systems should treat participants' time and effort as finite \citep{guillemin2009rapport, webster2013considerations}. By default, this should mean a fixed interview duration and a limited budget of follow-up questions, stated upfront as part of informed consent. Departing from the default budget of follow-up questions, for instance because pilot interviews show that additional probes yield substantively new material, should likewise be justified and reported. It also means that the system should respond to signs of fatigue, such as increasingly brief answers, by moving on rather than probing further. Participants should always be informed that they can decline to answer any question, or end the interview altogether, without consequences \citep{giehl2025being, robinson2023probing}. 

Informing the participants that they can decline questions or end the interview is more credible, when it is backed by platform affordances that do not depend on the model's cooperation. For example, in AInterviewer \citep{gaardhus2026ainterviewer} the participants can skip a question or end the interview at any point through dedicated interface buttons. They do not have to negotiate their exit with the AI system.

Across interviews, the same reasoning applies to the number of interviews collected. As discussed in \autoref{sec:inexhaustability}, respondents form a shared pool that every study draws on \citep{leeper2019have}. Empirical studies of saturation during normal qualitative interviews suggest that relatively few interviews are often enough to understand a phenomenon \citep{guest2006many, hennink2017code}. The size of an AI-led interview study should therefore be decided based on what the research question requires --  \textit{not} by what the system is capable of collecting. Reciprocity further means that researchers should not collect more open-ended accounts than they are committed and able to analyse with an appropriate level of attention. What that level is in any given case also needs justification. Each account solicited is a claim on the researchers' interpretive effort (see \autoref{sec:interpretative-debt}). How that claim can be honoured at scale, including when mixed-methods approaches are acceptable, is addressed in \autoref{sec:balancing_depth}.

Hence, it is the research question that sets the limit to the number of respondents -- not the system's capacity, or ready availability of respondents. For many qualitative questions, the saturation literature suggests that this limit is reached after relatively few interviews. Some research questions, however, genuinely require more. First, some phenomena are rare, unevenly distributed, or vary across subgroups in ways a small sample cannot capture. Here the sample may be expanded iteratively, with each round justified by ongoing analysis showing that saturation has not yet been reached \citep{hennink2022sample}. Second, experimental or comparative designs, for instance comparing groups or interviewing conditions, need samples large enough to support claims of statistical significance. Here the sample size should be fixed in advance through a power analysis \citep{cohen1988statistical}. Such designs also sharpen the reciprocity requirement: if hundreds of open-ended accounts are collected, a plan for analysing them with appropriate attention must be in place before data collection begins (see \autoref{sec:balancing_depth}). %
Whatever sample size is chosen, and how it was arrived at, should be documented and reported so that the costs imposed on interviewees can be assessed alongside the findings.

\subsection{Researchers should retain accountability for what is asked}
\label{sec:balancing_accountability}

As discussed in \autoref{sec:accountability}, removing the human interviewer does not remove accountability for what is asked, but moves it to the researchers who designed the system. Where the reciprocity principle (\autoref{sec:balancing_inexhaustability}) concerns \textit{how much} is asked of interviewees, we now consider  \textit{who decides what} is asked, and who answers for it. In this sense, this section is related to the treatment of interviewees and about which party is responsible during the conduct of AI-led interviews.

At the minimum, the researchers do have control of the design and development of the interview, and they should specify how the system \textit{should} behave in sufficient detail. This means always providing in-depth descriptions of the theme and the main questions of the interview itself. Furthermore, they should specify all the relevant background knowledge and knowledge objectives, as well as the pool of probes the system may choose from. Each part of the interview left to the model requires further justification. %

Designing an AI-led interview (as well as human-led interviews) involves many of such choices, and they concern not just \textit{whether} the model generates questions, but \textit{how much} of the interview it should be able to shape alone. We distinguish the following four levels as illustrative of different approaches, listed from the most to the least researcher control over the interview content of the interview:
\begin{enumerate}
\item[4.] \textit{predefined probes}: everything, including the follow-up questions, is predefined, and the system only chooses follow-up probes from the available pool of possible probes;
\item[3.] \textit{generated probes}: the topics, their order and the main questions are predefined, and only the follow-up probes are generated based on the interviewees' answers to the researchers' main questions;
\item[2.] \textit{generated main questions and probes}: the topics and their order are predefined, but the system formulates both the main questions based on the topics and aims described in the interview guide, and the follow-up probes based on the interviewees' answers; and
\item[1.] \textit{generated sections}: the system `decides' which topics to cover, in what order, and with what questions, based only on a general framing of the research question and how the particular interviews develop.
\end{enumerate}

\input{figures/control_levels}

This hierarchy is schematically shown in \autoref{fig:control}. At Levels 3 and 4, the system may also reword predefined questions to fit the conversation, as long as the content of the questions does not change. In practice, there may be more levels to tweak, and multiple ways to combine elements from the different levels. The four levels are not meant to capture every possible design, but to illustrate how control over the interview can be distributed between researchers and the models.  

Much of the current work using AI-led interviews operates at Levels 1 and 2, conducting open-ended interviews based on minimal prompts \citep[e.g.][]{geiecke2024conversations, chopra2023conducting}. At these levels, the model's own assumptions can enter the questions: \citet{jack2026automating} report that their chatbot's apparent `hunch' that qualitative analysis is time-consuming, led several respondents to discuss the time-saving potential of AI, a finding the authors may not have arrived at without these leading questions. Our proposed standard takes level four as the default. This way, the main questions are fixed and hence guaranteed to keep the interview tied to the research question, and to the topics the participants consented to. Choosing among predefined probes keeps some responsiveness to the interviewee's account, but every question remains one the researchers wrote and can answer for. Since these choices should be made separately for each part of the interview guide, researchers can also reserve the higher levels for the questions that need them, rather than choosing one level for the whole interview.

In line with the presumptive framing of our standards, researchers may move beyond predefined probes towards generated probes, main questions or sections, but the burden of justification increases with each level. Such a move is justified mainly where three conditions hold: (1) exploring an uncertain outcome space is itself the aim of the study, so that the relevant questions cannot be written in advance; (2) the topic carries low risk for participants; and (3) pilot testing has shown that the system behaves appropriately. The chosen level of control, and the reasons for it, should be reported alongside the findings.

Despite careful guide design, probabilistic systems may still not perform as expected in an interview, and the researchers would remain accountable for that. Instructions in the prompt are no guarantee: in one study, the AI interviewer opened nearly every follow-up with formulaic praise despite an explicit system-prompt instruction against it \citep{dam2026ai}. Hence, it is in their interest to conduct thorough pilot testing that covers long, multi-turn interviews across diverse scenarios. This includes, but is not limited to the ethically critical situations most likely to arise in the specific study (reluctance, refusal, distress, sensitive disclosures and drift beyond the consented topics), and ways to handle them.\footnote{AI interviewer systems should also be equipped with predefined procedures for ethically critical situations, such as skipping further probes, moving on to the next section, ending the interview, or pointing participants to relevant support. Since ending an interview can itself harm a participant who wishes to continue \citep{clay2025danger, pascoe2022afterlife}, these procedures should follow the participant's own signals, rather than maximising disclosure. Where appropriate, participants should be able to override an automated decision to move on.} Simulated interviewees can make such testing more systematic and extensive. However, since simulations capture real interview situations only to a limited extent (see \autoref{sec:accountability}), they should complement rather than replace pilots with human participants. The aim is not certainty, which open-ended interviewing cannot offer, but documented evidence that the system behaves appropriately in the situations researchers can foresee, and that the researchers did due diligence with respect to foreseeable problems.

Due diligence does not end at deployment. No researcher is present in the individual interview, and at scale no researcher can follow every interview live as it unfolds (\autoref{sec:accountability}). Researchers should therefore establish oversight during fieldwork. This includes a staged rollout, where a small first batch of interviews is reviewed before data collection is scaled up; ongoing review of a sample of transcripts; and automated flags for distress or sensitive disclosures that are routed to a named researcher who can follow up \citep{draucker2009developing}. After the interview, participants should receive a debriefing with contact details for a responsible researcher and, where relevant, support resources, so that someone can answer for the interview when the system cannot.%

\subsection{Ensuring adequate representation of all interviewee voices}%
\label{sec:balancing_depth}

As discussed in \autoref{sec:interpretative-debt}, it is important not to lose individual or group perspectives and disclosures, when scaling up the data collection process \citep{davidson2019big}. Analysis methods should be evaluated on their ability both to (1) identify macro phenomena across the corpus and (2) to highlight individual accounts, including those that diverge from the dominant patterns \citep{bednarek2024balancing}. If we fail to account for the latter, the result could be missing out on nuanced or outlier narratives. But it is those narratives that can be particularly helpful for ensuring a complete understanding of the phenomena during the knowledge construction phase \citep{paltridge2015data, gibbert2021using}. 

Our default position is that the data should be analysed by an accountable researcher, who can explain how any given account has shaped the analysis. While machine-assisted approaches can make large-scale qualitative analysis more practicable than relying solely on manual readings, use of such tools should support and extend, rather than replace, researchers’ interpretive work \citep{martin2026comparing, chandrasekar2024making}. Finally, fully LLM-based approaches should be avoided, as LLM-generated codes and interpretations can misrepresent data and introduce systematic bias, potentially producing misleading conclusions \citep{ashwin2026using, jack2026automating, BaumannRottgerEtAl_2025_Large_Language_Model_Hacking_Quantifying_Hidden_Risks_of_Using_LLMs_for_Text_Annotation}.

Besides quality issues, fully automated analysis is generally incompatible with the effort reciprocity principle. Furthermore, delegating the interview to an AI system does not change whom the interviewee is in a relationship with: since the system cannot be held accountable, the obligations of the interview relationship remain with the researcher who deployed it. Thus, it is the researcher who must be able to, for instance, defend inclusion or exclusion of a given quote. LLMs could easily generate any amount of plausible justifications for any analysis, but they cannot be held accountable for that either. This would even be the case if the justifications were faithful to the real decision-making process of the model performing the analysis, which is by itself not guaranteed \citep{turpin2023language, lanham2023measuring}. 

Between full manual reading and fully automated analysis lie mixed-methods approaches, where computational methods select accounts for close reading (\autoref{sec:interpretative-debt}). These pay the interpretative debt only in part, since they rely on the selection method to surface the accounts that matter \citep{carlsen2022computational}. We therefore treat them as a compromise that requires justification, not as a blanket solution. Such a compromise can be justified pragmatically where the research question itself requires a very large corpus, and the size of the study has been justified as described in \autoref{sec:balancing_inexhaustability}. Researchers should then report how accounts were selected for reading, and check that the selection includes divergent and minority accounts, not only the most typical ones.

This approach (compromises require justification) is overall comparable to the approach we advocate to accountability for the actions of AI interviewer systems during interview in \autoref{sec:balancing_accountability} (maximizing the researcher control over the content of the interview, and documenting due diligence). Justification matters even more in the analysis stage than during the interview. The AI interviewer system is designed around the research question, and its interview guide can be fixed and pilot-tested beforehand, so it is relatively straightforward to establish whether the researchers did due diligence. The results of qualitative analysis, by contrast, are unknown in advance and cannot easily be verified. Hence, any assumptions and compromises in the analysis must be clearly justified.

\subsection{Researchers should retain control over interview data}
\label{sec:balancing_confidentiality}

As discussed in \autoref{sec:confidentiality}, when AI-led interviews rely on commercial LLMs hosted by third-party providers, participants' words leave the research team during the interview itself, and may be stored, logged or processed outside the researchers' control\footnote{Currently, even zero data retention enterprise contracts may not actually mean `zero data retention' \cite{Anthropic_2026_have_zero_data_retention_agreement_with_Anthropic_What_products_does_it_apply_to_Anthropic_Privacy_Center, openai2026yourdata}.}. Unlike a transcript, the live conversation cannot be fully anonymised first. Locally run redaction can remove names and places before the text is sent \citep{lison2021anonymisation, pilan2022tab}, but not the distinctive phrasing that may still identify a participant \citep{saunders2015anonymising, staab2024beyond}. The model also needs access to the participant's own words to formulate or select its next question. 

Our default position is therefore that AI-led interviews should run on open-weight models hosted on infrastructure controlled by the researchers or their institution \citep[see also][]{spirling2023open, palmer2024proprietary}. This may cost some quality in the interaction (\autoref{sec:confidentiality}), but the cost is likely to be smaller under the proposed default level of control in \autoref{sec:balancing_accountability}, where the model chooses among predefined probes rather than writing its own questions. The pilot testing described there can also show whether a given model is good enough for the study.

Whichever model is used, researchers should limit what is exposed, and to whom. Details collected for recruitment or consent, such as names, contact details and background variables, should be kept out of the model's prompt, unless the interview needs them. They should be stored apart from the transcripts, linked only through a pseudonymous identifier. Transcripts should be accessible only to named members of the research team, stored on infrastructure approved for personal data rather than on general-purpose cloud services, and kept no longer than the study needs. Finally, consent to take part in an interview is distinct from consent to having its transcript archived, shared or reused \citep{parry2004whose}. Participants should be asked for these separately, so that they can agree to the interview without agreeing to its release.

Before any transcript is shared or released, it should be de-identified, including details that could be used to identify participants through triangulation \citep{saunders2015anonymising, kaiser2009protecting}. Since full anonymity cannot be promised for qualitative material (\autoref{sec:before}), and LLMs have been shown to re-identify participants in a released AI-interview corpus \citep{li2026agentic}, releasing full transcripts should be the exception rather than the rule.

Unlike the other standards, this one leaves little room for divergence. Of the three reasons for our precautionary stance (\autoref{sec:standard}), irreversibility applies most directly here: once a participant's account has been sent to a third party, it cannot be recalled. Contractual terms do not restore that control. Retention agreements may not cover every product, and providers can be legally compelled to preserve or disclose data regardless of what they have agreed with their customers, as illustrated by the preservation order in the \textit{New York Times} lawsuit against OpenAI \citep{nyt2025preservationorder, openai2025nytresponse} and by the US CLOUD Act \citep{cloudact2018}. If no model the researchers can host performs well enough for a study, the appropriate response is to increase the control over the interview (\autoref{sec:balancing_accountability}) or to use human interviewers, not to send the interviews elsewhere. Commercial models can still be used where no participant data are involved, for example when developing the system or piloting it with simulated interviewees.

\section{Conclusion}

This study considers the ethical issues in AI-led interviews, grounded in analysis of the ethical requirements of qualitative interviews in social science literature. We identified five core tensions that arise when replacing humans with Large Language Models as conductors of qualitative interviews: truthfulness vs empathy, depth vs restraint, responsiveness vs control, being counted vs being understood, and model performance vs confidentiality. We further propose a new ethical standard for how to address these tensions, based on the principles of \textit{truthfulness, restraint, control, being understood, and confidentiality}. We offer practical guidelines about how future researchers should navigate these nuanced issues, and consider the possible trade-offs.

\section*{Acknowledgements}

Generative AI was used in early stages of writing for transcription and summarisation of early notes, and later for proof-editing of their own text by a dyslexic author. It also assisted in generation of latex code, and suggesting relevant literature (subsequently read by the authors). Any generated text was fully revised manually. All content originates from the authors or from the cited sources.

This work was supported by a research grant ([VIL69261]) from Villum Fonden.

\section*{Positionality statement}
This research was conducted by an interdisciplinary team of NLP and Sociology researchers. Several authors have personal expertise in designing and conducting human-led interviews, and the team is also responsible for the development of an tool for the design and conduct of AI-led qualitative research. We therefore approach this topic as both researchers who aim to improve the ethical practices in this area of NLP, based on the best social science practices, and stakeholders who actively work on development of AI-led interviewing as a method. %

We acknowledge that the position expressed in this work come from a narrow set of institutions in the Global North. It does not reflect the ethical perspectives worldwide, neither on the principles of qualitative interviewing, nor on the assumptions behind LLM-based systems. As a position paper, the goal is not to survey all possible approaches, but to present and motivate our position.

\bibliographystyle{compling}
\bibliography{custom,COLI_template}
\clearpage

\end{document}

%% file: figures/tensions_and_standards_table.tex
\begin{table}[!tbp]
\centering
\footnotesize
\caption{Ethical tensions introduced by AI-led interviews, the ethical standard proposed for each, our default position, and the cost this default accepts.}
\label{tab:tensions_standards}
\begin{tabularx}{\textwidth}{@{}>{\raggedright\arraybackslash}p{3.5cm}
                               >{\raggedright\arraybackslash}p{2.4cm}
                               >{\raggedright\arraybackslash}X
                               >{\raggedright\arraybackslash}p{2.4cm}@{}}
\toprule
Tension & Ethical standard & Default position & Accepted cost \\
\midrule
\textbf{Truthfulness vs.\ empathy}\newline Acknowledging emotions eases the conversation but may misrepresent the nature of the encounter.
  & AI interview systems should be truthful (\S\ref{sec:solving_empathy})
  & No expressions of emotional empathy, as performed empathy is deceptive. Any use of emotional empathy must be explicitly justified.
  & A less affirming conversational experience. \\
\addlinespace
\textbf{Depth vs.\ restraint}\newline An AI system never tires, which intensifies the tension between eliciting elaborated accounts and respecting how much interviewees wish to disclose.
  & AI-interview studies should respect and reciprocate interviewee effort (\S\ref{sec:balancing_inexhaustability})
  & Every demand on interviewees, within and across interviews, should be justified by the research question and reported. Don't waste the interviewees' time.
  & Some potentially valuable material may go unexplored. \\
\addlinespace
\textbf{Responsiveness vs.\ control}\newline Without a human interviewer, there is an even greater need to anticipate how the interview will unfold, but open-ended interviews cannot be fully predicted.
  & Human researchers should retain accountability for what is asked (\S\ref{sec:balancing_accountability})
  & Researchers should pre-define both the main questions and probes; the system only selects among predefined probes (Level~4 in the control hierarchy proposed in \autoref{fig:control}).
  & Less scope to pursue topics raised by the interviewees themselves. \\
\addlinespace
\textbf{Being counted vs.\ being understood}\newline Scale includes more accounts but makes it harder to ensure each can shape the interpretation.
  & All interviewees' voices should be represented (\S\ref{sec:balancing_depth})
  & An accountable human researcher should analyse the data and be able to explain how any given account has shaped the analysis.
  & Limits on scale, and greater analytical effort for the researchers. \\
\addlinespace
\textbf{Model performance vs.\ confidentiality}\newline The most capable models may require data processing outside researchers' control.
  & Interview data should remain under researchers' control (\S\ref{sec:balancing_confidentiality})
  & AI-led interviews should run on open-weight models hosted on infrastructure controlled by the researchers or their institution.
  & Potentially lower model performance, and a need for more advanced technical resources. \\
\bottomrule
\end{tabularx}
\end{table}

%% file: figures/control_levels.tex
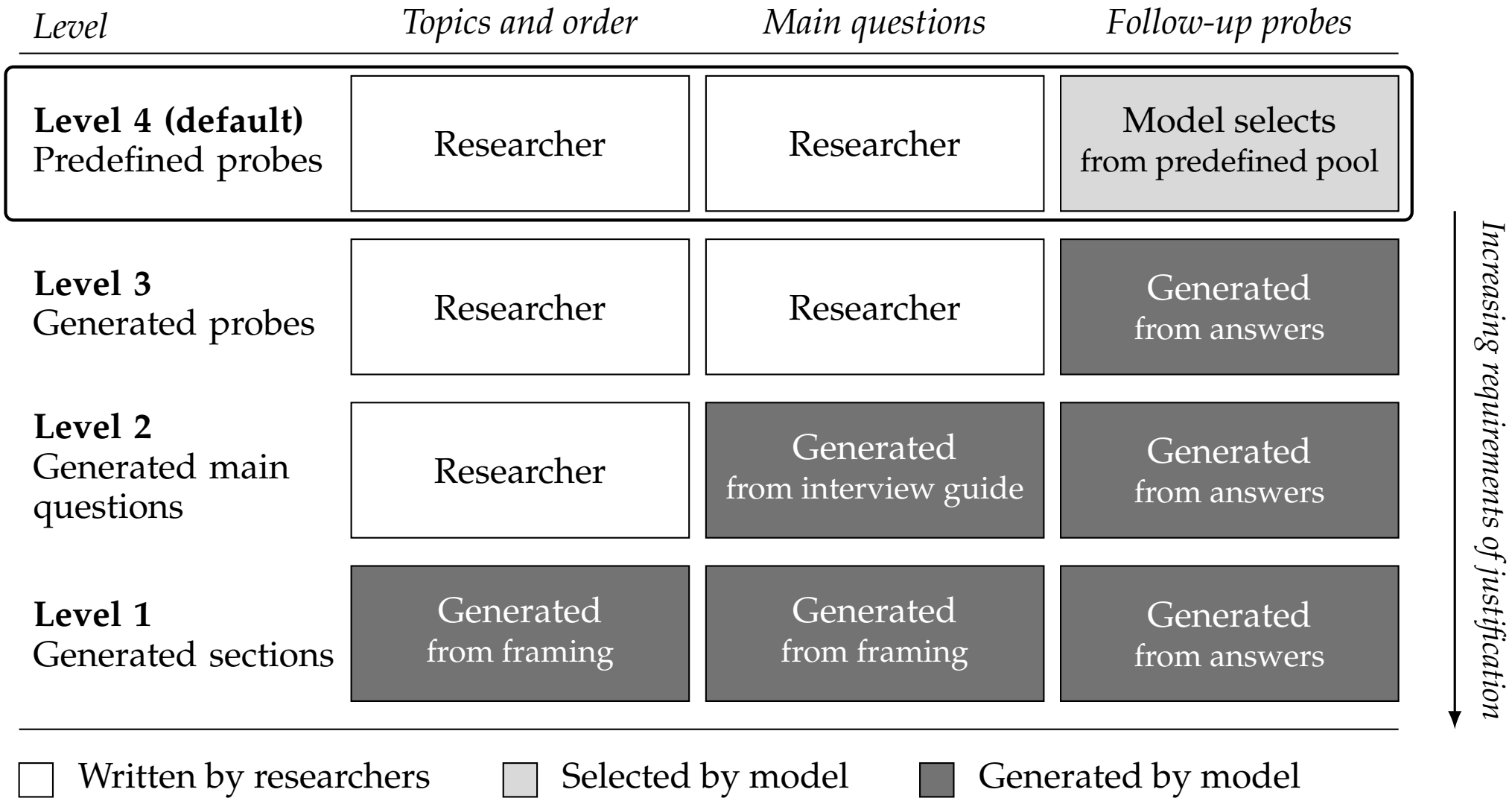
\begin{figure}[!t]
\centering
\begin{tikzpicture}[
  cell/.style={draw, line width=0.4pt, minimum width=3.0cm, minimum height=1.2cm, inner xsep=4pt, align=center, font=\small},
  res/.style={cell, fill=white},
  sel/.style={cell, fill=gray!30},
  gen/.style={cell, fill=black!55, text=white},
  lvl/.style={anchor=west, align=left, text width=2.8cm, font=\small},
  head/.style={font=\small\itshape, align=center},
  swatch/.style={draw, line width=0.4pt, minimum size=0.3cm, inner sep=0pt}
]
\node[head, anchor=west] at (0,1.05) {Level};
\node[head] at (4.45,1.05) {Topics and order};
\node[head] at (7.6,1.05) {Main questions};
\node[head] at (10.75,1.05) {Follow-up probes};
\draw[line width=0.4pt] (0,0.8) -- (12.25,0.8);

\node[lvl] at (0,0) {\textbf{Level 4 (default)}\\Predefined probes};
\node[res] at (4.45,0) {Researcher};
\node[res] at (7.6,0) {Researcher};
\node[sel] at (10.75,0) {Model selects\\{\footnotesize from predefined pool}};
\draw[line width=0.8pt, rounded corners=2pt] (-0.12,0.68) rectangle (12.37,-0.68);

\node[lvl] at (0,-1.45) {\textbf{Level 3}\\Generated probes};
\node[res] at (4.45,-1.45) {Researcher};
\node[res] at (7.6,-1.45) {Researcher};
\node[gen] at (10.75,-1.45) {Generated\\{\footnotesize from answers}};

\node[lvl] at (0,-2.9) {\textbf{Level 2}\\Generated main\\questions};
\node[res] at (4.45,-2.9) {Researcher};
\node[gen] at (7.6,-2.9) {Generated\\{\footnotesize from interview guide}};
\node[gen] at (10.75,-2.9) {Generated\\{\footnotesize from answers}};

\node[lvl] at (0,-4.35) {\textbf{Level 1}\\Generated sections};
\node[gen] at (4.45,-4.35) {Generated\\{\footnotesize from framing}};
\node[gen] at (7.6,-4.35) {Generated\\{\footnotesize from framing}};
\node[gen] at (10.75,-4.35) {Generated\\{\footnotesize from answers}};

\draw[-latex, line width=0.6pt] (12.75,-0.6) -- (12.75,-5.2);
\node[rotate=-90, font=\footnotesize\itshape, anchor=south] at (12.8,-2.9) {Increasing requirements of justification};

\draw[line width=0.4pt] (0,-5.2) -- (12.25,-5.2);
\node[swatch, fill=white] at (0.15,-5.65) {};
\node[anchor=west, font=\small] at (0.4,-5.65) {Written by researchers};
\node[swatch, fill=gray!30] at (4.45,-5.65) {};
\node[anchor=west, font=\small] at (4.7,-5.65) {Selected by model};
\node[swatch, fill=black!55] at (8.15,-5.65) {};
\node[anchor=west, font=\small] at (8.4,-5.65) {Generated by model};
\end{tikzpicture}
\caption{Four levels of researcher control over the content of AI-led interviews. At Level~4, our proposed default, the model only chooses among probes the researchers wrote; each lower level lets the model generate a larger part of the interview, and requires more justification.}
\label{fig:control}
\end{figure}